\documentclass{ifacconf}

\usepackage{graphicx}      
\usepackage{natbib}        

\usepackage{booktabs}
\usepackage{caption}
\usepackage{cuted}
\usepackage{xcolor}
\usepackage{booktabs}
\usepackage{graphicx}
\usepackage{amsmath}
\usepackage{amsfonts}
\usepackage{algorithm}
\usepackage{algpseudocode}
\usepackage{cuted}
\usepackage{caption}
\usepackage{algorithm}
\usepackage{algpseudocode}
\begin{document}
\begin{frontmatter}

\title{Emergent Effects of Misleading Supplier Behaviour in Multi-Agent Systems} 


\author[First]{Guangya Hao}
\author[First]{Ge Zheng}
\author[First]{Lea Karbevska}
\author[Second]{Mike Shemko}
\author[Second]{Ed Prosser-Snelling}
\author[First,Third]{Alexandra Brintrup}

\address[First]{University of Cambridge, Cambridge, United Kingdom.}

\address[Second]{National Health Service (NHS), United Kingdom.}

\address[Third]{The Alan Turing Institute, London, United Kingdom.}
\address{E-mail: \{gh540, ab702\}@cam.ac.uk.}

\begin{abstract}                
Supply chain operations rely on information from suppliers that may not accurately reflect suppliers' actual operating conditions. This study investigates how misleading supplier behaviours generate emergent effects in supply chain systems. Using historical delivery records from an engineering company, we train agent profiles which are used to specify and simulate supplier profiles. Five supplier profiles are examined across different supply network topologies and demand shocks. Optimistic and conservative agents produce the largest service losses, while network topology influences backlog amplification and ordering variability. These findings highlight how individual misleading supplier behaviours can give rise to collective operational risks in supply chain networks.
\end{abstract}


\end{frontmatter}

\section{Introduction}
\label{sec:introduction}

Supply chain operations depend on both the physical flow of materials and the exchange of information between firms~\citep{Lee1997InformationDistortion}. Buyers rely on information reported by suppliers, such as promised delivery dates, expected delays, available capacity, and order status, to make procurement, inventory, and production decisions~\citep{Namdar2024CascadingDisruptions}. When reported information differs from suppliers' actual operating conditions, buyers may make decisions based on an inaccurate understanding of the supply chain ~\citep{Shi2026TemporalModeling,Prasetia2026CollaborativeAdaptation}. Although the emergent effects of individual behavioural traits, 
such as shortage gaming, have been extensively 
examined~\citep{Lee1997InformationDistortion,Bray2019RationGaming}, 
the combination of different behavioural types and their 
emergent impacts on system-level outcomes remain underexplored. Some of the behavioural traits of suppliers could include overly optimistic delivery dates,  provision of overly conservative estimates, withholding operational information, or delay updates in response to changing conditions~\citep{Prasetia2026CollaborativeAdaptation,hao2026memoey}. Such discrepancies do not necessarily arise from deliberate deception but may also reflect operational uncertainty, commercial pressure, or limitations in information sharing. In this study, we refer to these reporting patterns as \emph{misleading supplier behaviours}, where the information communicated to downstream firms systematically differs from the supplier's underlying state. 

The consequences of misleading supplier behaviour can extend beyond individual supplier--buyer relationships. For example, an optimistic delivery report can cause a buyer to postpone corrective action, whereas a conservative estimate can lead to unnecessary inventory accumulation or additional orders. As firms adjust their decisions in response to the information received, the consequences can propagate through the supply network and affect other firms. The resulting system-level effects depend not only on how suppliers report information but also on their topological positions within the network, the availability of alternative suppliers, and the responses of other firms.

Previous studies have shown that supply network topology influences the propagation of disruptions and the effectiveness of risk management strategies \citep{Ledwoch2018SupplyNetworkTopology,hao2026detecting}. Depending on its structure, a supply network may contain local disruptions or allow them to develop into wider cascading effects \citep{Namdar2024CascadingDisruptions}. Recent multi-agent studies have also examined how decentralised communication and coordination influence the bullwhip effect and other system-level outcomes \citep{Jannelli2025AgenticLLMs,ElNakib2026SupplierRewiring,Prasetia2026CollaborativeAdaptation,zheng2026multilayer}. However, many simulation studies rely on assumed behavioural parameters rather than supplier characteristics derived from empirical data. Moreover, limited attention has been paid to how misleading supplier behaviours interact with network topology, and how their mix and prevalence within the network, and changing operational conditions to generate emergent system-level effects. These gaps motivate the central research question of this study:

\emph{How do misleading supplier behaviours generate emergent effects in multi-agent systems?}

\begin{figure}[t]
\centering
\includegraphics[width=\columnwidth]{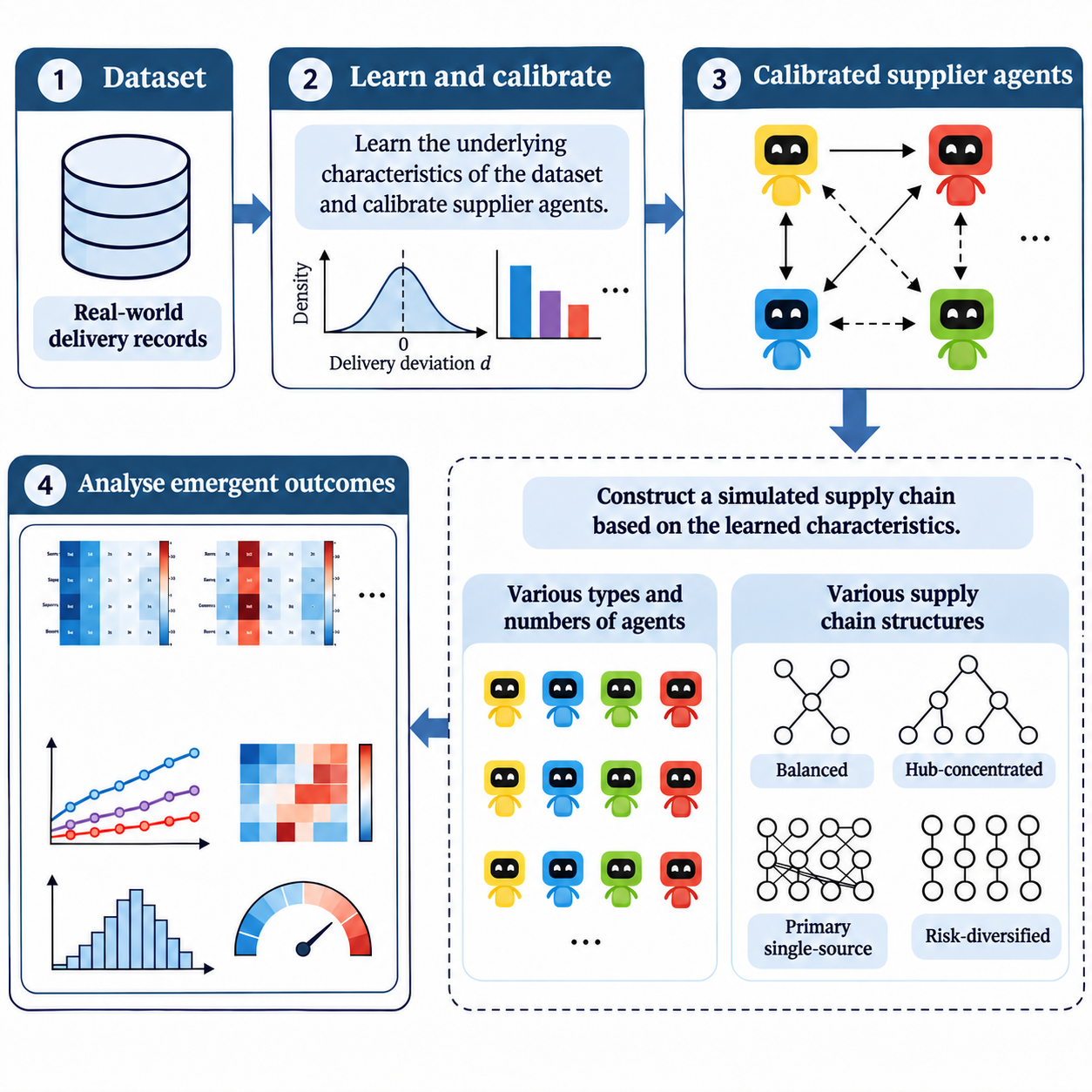}
\caption{Overview of the proposed framework, from empirical characterisation and agent calibration to supply network construction and emergent behaviour analysis.}
\label{main_figure}
\end{figure}

To address this question, we develop an empirically calibrated multi-agent supply chain simulation framework, as illustrated 
in Figure~\ref{main_figure}. We first extract the underlying behavioural patterns from a real-world dataset, including delivery deviations, variability, early and on-time delivery frequencies, and delay probabilities. These characteristics are used to construct and calibrate heterogeneous supplier agents. The simulated delivery outcomes are then compared with the empirical observations to assess whether the calibrated agents reproduce the main characteristics of the original dataset. Once calibrated, these agents can be used to construct simulated supply networks with different agent populations, reporting behaviours, and network structures.

To examine the effects of misleading supplier behaviours, we keep the physical delivery behaviour calibrated from historical records unchanged while varying suppliers' reporting behaviours. Five misleading reporting behaviours are examined: optimistic, conservative, withholding, reactive, and strategic. Four supply network topologies are considered: balanced-distributed, hub-concentrated, primary single-source, and risk-diversified networks. We further vary the proportion of misleading agents and introduce a common demand shock to investigate how local reporting behaviours translate into system-level effects under different network and operational conditions.

The results show that misleading supplier reporting can generate 
substantial system-level effects even when the underlying 
delivery process remains unchanged. These effects vary with reporting 
mechanisms, behavioural prevalence, and network topology. The main contributions of this paper are as follows:

\begin{itemize}

    \item We develop an empirically calibrated multi-agent simulation framework that captures supplier heterogeneity and reproduces the main delivery characteristics observed in real-world data.

    \item We formalise misleading supplier reporting behaviours while distinguishing between suppliers' physical delivery processes and the information communicated to downstream firms.

    \item We investigate how reporting behaviour, misleading-agent prevalence, and supply network topology interact to generate emergent effects in service performance, backlog propagation, ordering variability, and observed supplier reliability.

    \item We examine the temporal evolution of reporting-induced effects under external demand shocks, providing insights into the emergence, persistence, and recovery of system-level disruptions.

\end{itemize}

This study highlights the role of supplier-reported information as a source of supply chain risk and provides an empirically grounded framework for investigating how individual reporting behaviours translate into collective operational outcomes.

The remainder of this paper is organised as follows. Section 2 discusses misleading supplier behaviour in supply chain operations. Section 3 presents the empirical calibration and validation of supplier agents using industrial delivery records. Section 4 describes the experimental design and examines the emergent effects of misleading supplier reporting. Section 5 concludes the paper and discusses research limitations and future directions.

\section{Misleading Supplier Behaviour and Supply Chain Scenarios}
\label{sec:supply-chain-scenarios}

Supply chain decisions rely on information reported by suppliers, yet buyers often have limited visibility of suppliers' actual operating conditions. Discrepancies between reported information and physical conditions can influence downstream decisions and supply chain performance \citep{Tong2016InformationAsymmetry,Vinayavekhin2026SignallingTheory}. We discuss misleading supplier reporting in two broad settings: changing operational conditions and interactions within supply networks.

\subsection{Misleading Reporting under Changing Operational Conditions}
\label{subsec:operational-conditions}

Supply chain operations are subject to changes in demand, order requirements, production capacity, and fulfilment conditions. As these conditions evolve, previously reported information may no longer reflect suppliers' actual operating states \citep{Hao2026ContinualTestTime,hao2026continuallearn}. Three common scenarios are discussed below.

\textbf{Delivery and fulfilment changes.}
Promised delivery dates can become inaccurate as production or transportation conditions change. Optimistic reports can delay corrective action, whereas conservative estimates can lead to unnecessary inventory accumulation or additional orders \citep{Tong2016InformationAsymmetry,Vinayavekhin2026SignallingTheory}.

\textbf{Demand and order changes.}
Unexpected changes in demand can place pressure on suppliers' production capacity and delivery commitments. Ordering decisions based on inaccurate information can amplify operational variability along the supply chain \citep{Lee1997InformationDistortion,Jannelli2025AgenticLLMs}.

\textbf{Disruptions and operational risks.}
Material shortages, capacity reductions, and transportation delays require timely information exchange. Withholding or delaying operational updates can reduce risk visibility and allow local problems to propagate before corrective action is taken \citep{Namdar2024CascadingDisruptions,HartNibbrig2025AdaptiveResilience,Shi2026TemporalModeling}.

\subsection{Misleading Reporting in Supply Network Interactions}
\label{subsec:relationships-networks}

The consequences of misleading reporting also depend on how suppliers and buyers interact within the supply network. Similar reporting behaviours can produce different operational outcomes depending on network configuration, sourcing dependence, and inter-firm coordination.

\textbf{Network configuration and sourcing dependence.}
The impact of topology both stems from its moderating effect on propagation, and the ability of the network to withstand or respond to disruptions. Highly connected suppliers can influence multiple downstream firms, while buyers relying heavily on a single supplier have fewer sourcing alternatives \citep{Ledwoch2018SupplyNetworkTopology,Namdar2024CascadingDisruptions}.

\textbf{Supplier reliability and coordination.}
Buyers assess supplier reliability through historical performance and previous interactions. Misleading reports can distort these assessments and reduce the effectiveness of inter-firm coordination \citep{Jannelli2025AgenticLLMs,Prasetia2026CollaborativeAdaptation}.

\textbf{Propagation and cascading effects.}
Misleading supplier reports can alter buyers' sourcing, ordering, and inventory decisions, which subsequently affect other firms. Through these interdependencies, local reporting behaviours can generate wider operational consequences \citep{ElNakib2026SupplierRewiring,Shi2026TemporalModeling}.

Taken together, these scenarios illustrate how misleading supplier reporting can arise under changing operational conditions and how its consequences may propagate through supply networks. Multi-agent simulation allows us to investigate how individual reporting behaviours give rise to emergent system-level effects.

\section{Case Study: Empirical Calibration and Validation of Supplier Agents}
\label{sec:case-study}

This case study uses historical delivery records from  an engineering company  to characterise supplier delivery behaviour and calibrate heterogeneous supplier agents. The calibrated agents are validated against empirical observations and subsequently used to construct simulated supply networks.

\subsection{Industrial Case and Data Preparation}
\label{subsec:data-preparation}

The dataset contains 2,413 historical delivery records across 24 anonymised supplier profiles. After excluding 46 records with negative planned lead times, 2,367 observations were retained for calibration.

The delivery deviation of order $i$ is defined as

\begin{equation}
d_i =
t_i^{\mathrm{receipt}}
-
t_i^{\mathrm{performance}},
\end{equation}

where $t_i^{\mathrm{receipt}}$ and $t_i^{\mathrm{performance}}$ denote the actual receipt date and reference delivery date, respectively. Accordingly, $d_i<0$ indicates early delivery, $d_i=0$ indicates exact on-time delivery, and $d_i>0$ indicates late delivery.

\subsection{Supplier Heterogeneity and Agent Calibration}
\label{subsec:supplier-calibration}

The dataset records reveal considerable heterogeneity in supplier delivery performance. The number of observations per supplier profile ranges from 23 to 477, with a median of 53. Supplier-level mean delivery deviations range from 13.50 days early to 25.69 days late, while late-delivery rates range from 0\% to 66.04\%.

Each agent is calibrated using its supplier-specific delivery distribution, capturing delivery frequencies, variability, and extreme deviations. Partial pooling is applied to account for differences in sample size. Profiles with more observations retain greater weight in their individual estimates, while those with fewer observations are adjusted towards the overall empirical distribution.

Delivery outcomes are simulated at a daily resolution based on 
the calibrated physical delivery behaviour and subsequently 
mapped to weekly time steps for the supply network experiments.

\subsection{Validation of Calibrated Agents}
\label{subsec:empirical-validation}

To assess whether the calibrated agents reproduce the delivery characteristics of the  dataset, 2,000 predictive simulation replications were conducted, each generating 2,367 delivery outcomes. Table~\ref{tab:empirical-simulated-validation} compares the empirical and simulated delivery characteristics.

\begin{strip}
\centering

\captionof{table}{Empirical and simulated delivery characteristics based on 2,000 predictive replications.}
\label{tab:empirical-simulated-validation}

\begingroup
\small
\setlength{\tabcolsep}{6pt}
\renewcommand{\arraystretch}{1.05}

\begin{tabular}{lcccc}
\toprule
\textbf{Measure} &
\textbf{Empirical} &
\textbf{Simulated mean} &
\textbf{95\% predictive interval} &
\textbf{Within PI} \\
\midrule

Early delivery
& 62.82\% & 63.17\% & [61.38\%, 64.98\%] & Yes \\

Exact on-time delivery
& 7.48\% & 7.19\% & [6.21\%, 8.20\%] & Yes \\

Late delivery
& 29.70\% & 29.64\% & [27.93\%, 31.35\%] & Yes \\

More than 14 days late
& 12.55\% & 12.54\% & [11.28\%, 13.86\%] & Yes \\

More than 30 days late
& 6.76\% & 6.79\% & [5.83\%, 7.77\%] & Yes \\

More than 60 days late
& 3.46\% & 3.48\% & [2.79\%, 4.22\%] & Yes \\

More than 30 days early
& 5.11\% & 5.25\% & [4.39\%, 6.13\%] & Yes \\

More than 60 days early
& 2.03\% & 2.07\% & [1.52\%, 2.66\%] & Yes \\

Mean deviation (days)
& $-1.28$ & $-1.46$ & [$-3.15$, 0.20] & Yes \\

Median deviation (days)
& $-4.00$ & $-3.69$ & [$-4.00$, $-3.00$] & Yes \\

Standard deviation (days)
& 42.11 & 42.29 & [37.12, 47.64] & Yes \\

\bottomrule
\end{tabular}
\endgroup

\par\medskip

\parbox{0.88\textwidth}{%
\footnotesize
\textit{Notes:} The 95\% predictive intervals are defined by the 
2.5th and 97.5th percentiles across 2,000 replications. 
PI denotes predictive interval.
}

\end{strip}

All 11 empirical measures fall within their corresponding 95\% predictive intervals. The simulated early, exact on-time, and late-delivery rates differ from their empirical counterparts by 0.35, $-0.29$, and $-0.06$ percentage points, respectively. Across the eight probability measures, the root mean squared error is 0.17 percentage points, and the mean absolute error is 0.12 percentage points.

The simulated mean, median, and standard deviation are also close to their empirical counterparts, indicating that the calibrated agents reproduce the main delivery characteristics observed in the  dataset. This assessment serves as an internal predictive validation of the calibrated supplier agents.

\subsection{Construction of Multi-Agent Supply Networks}
\label{subsec:calibration-role}

The calibrated supplier agents provide the basis for constructing supply networks with different agent populations, reporting behaviours, and network topologies.

Of the 24 calibrated supplier profiles, one non-specific placeholder was excluded from network-node assignment. The remaining 23 profiles were incorporated into the 40-agent network, with 17 additional agents generated through deterministic, archetype-stratified profile replication. Each replicated agent independently samples its demand and physical delivery deviations.

Throughout the experiments, the calibrated physical delivery 
behaviour remains unchanged, while misleading reporting 
mechanisms modify only the information communicated between 
agents. This separation allows us to investigate how individual 
reporting behaviours generate emergent effects under different 
network and operational conditions.

\section{Experimental Results and Discussion}
\label{sec:emergent-effects}

After validating the calibrated supplier agents, we investigate how misleading supplier reporting generates emergent effects under different supply network configurations. The experiments vary the reporting mechanism, the proportion of misleading agents, and the network topology, while keeping the calibrated physical delivery behaviour unchanged.

\subsection{Experimental Design}
\label{subsec:emergent-design}

The simulated supply network comprises 40 agents across three tiers: 14 upstream suppliers, 14 intermediate firms, and 12 market-facing firms. Four network topologies are considered, each containing 78 directed supply links but differing in link allocation and sourcing weights:

\begin{itemize}
    \item \textbf{Balanced-distributed:} sourcing relationships are distributed across the network, with three suppliers per purchasing agent.

    \item \textbf{Hub-concentrated:} two central suppliers and one peripheral supplier receive sourcing weights of 45\%, 35\%, and 20\%, respectively.

    \item \textbf{Primary single-source:} one primary supplier receives 80\% of the purchasing allocation, with 10\% assigned to each backup supplier.

    \item \textbf{Risk-diversified:} each purchasing agent sources equally from low-, medium-, and high-risk suppliers.
\end{itemize}

Five misleading reporting mechanisms are examined:

\begin{itemize}
    \item \textbf{Optimistic reporting:} reports delivery 14 days earlier than the internal estimate.

    \item \textbf{Conservative reporting:} reports delivery 14 days later than the internal estimate.

    \item \textbf{Information withholding:} retains the previous report with a probability of 0.5 when a delay is anticipated.

    \item \textbf{Reactive reporting:} postpones the communication of an anticipated delay by 14 days.

    \item \textbf{Strategic reporting:} under predefined operational or commercial pressure, reports delivery seven days earlier than the internal estimate or withholds the update with a probability of 0.35.
\end{itemize}

These mechanisms are controlled experimental assumptions rather than empirical estimates of supplier reporting practices.

Each mechanism is tested at prevalence levels of 10\%, 30\%, and 50\%, corresponding to 4, 12, and 20 misleading agents. A truthful-reporting scenario serves as the control for each topology.

Each simulation runs for 104 weeks, including a 26-week warm-up period and a 30\% demand increase during weeks 41--52. Each condition is evaluated using 30 matched random seeds, with agent identities, reporting assignments, demand draws, and physical delivery deviations matched across control and treatment scenarios.

\subsection{Evaluation Metrics}
\label{subsec:evaluation-metrics}

Six metrics are used to evaluate operational performance, information quality, and perceived supplier reliability:

\begin{itemize}
    \item \textbf{Backlog-adjusted service level:} demand fulfilment accounting for outstanding backlog.

    \item \textbf{Backlog amplification:} accumulation and propagation of unfulfilled orders across the network.

    \item \textbf{Bullwhip ratio:} amplification of ordering variability relative to demand variability.

    \item \textbf{Reporting error:} discrepancy between reported and actual delivery outcomes.

    \item \textbf{Information-withholding frequency:} frequency of withheld operational updates.

    \item \textbf{Observed reliability trust:} consistency between reported and observed delivery outcomes, reflecting perceived reliability rather than supplier honesty.
\end{itemize}

Backlog-adjusted service level serves as the primary performance measure. Treatment effects are evaluated using mean paired differences, 95\% confidence intervals, and paired statistical tests with Holm correction.

A prevalence threshold is identified when service deterioration is statistically significant and exceeds one percentage point. Cascade onset requires a service loss of at least one percentage point for two consecutive weeks during the demand shock, with the upper 95\% confidence bound below zero.

\subsection{Experimental Results}
\label{subsec:emergent-results}

The results examine three aspects of emergence: supplier behaviour, network topology, misleading-agent prevalence, and temporal evolution under a demand shock. All effects are measured relative to topology-matched truthful-reporting controls.

\begin{figure}[t]
\centering
\includegraphics[width=\columnwidth]{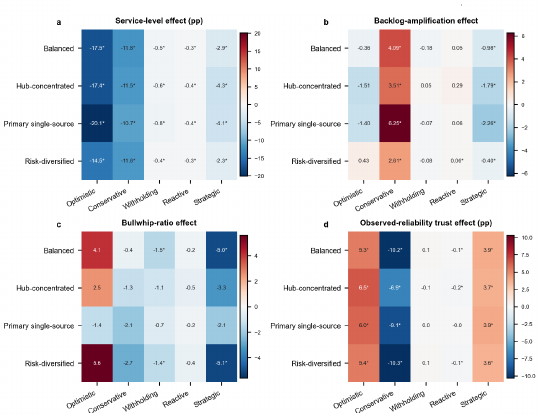}
\caption{Effects of misleading reporting across four network topologies at 50\% prevalence.}
\label{fig:topology-mechanism-effects}
\end{figure}

\begin{figure}[t]
\centering
\includegraphics[width=\columnwidth]{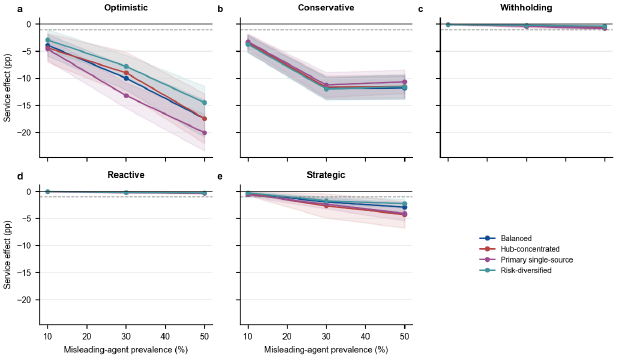}
\caption{Service-level changes across different misleading-agent prevalence levels.}
\label{fig:prevalence-thresholds}
\end{figure}

\begin{figure}[t]
\centering
\includegraphics[width=\columnwidth]{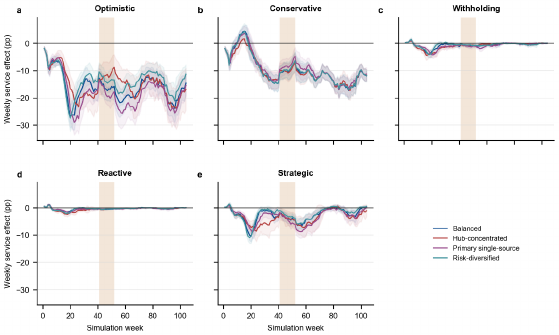}
\caption{Temporal evolution of reporting-induced service deterioration under a demand shock.}
\label{fig:time-cascade}
\end{figure}

\textbf{Effects of reporting mechanisms and network topology.}
Figure~\ref{fig:topology-mechanism-effects} compares the five 
reporting mechanisms across four network configurations at 
50\% prevalence. Optimistic reporting produces the largest 
service reduction (14.52--20.05 percentage points), followed 
by conservative (10.67--11.78) and strategic reporting 
(2.25--4.30). Information withholding and reactive reporting 
produce losses below one percentage point. One possible 
explanation is that optimistic reporting causes buyers to 
underestimate delivery risks and postpone corrective actions, 
allowing unmet demand to accumulate.

Conservative reporting increases backlog amplification across 
all topologies, particularly in the primary single-source 
network. Under optimistic reporting, the risk-diversified 
network experiences the smallest service loss but the largest 
increase in the bullwhip ratio. This suggests that sourcing 
diversification may help maintain service performance at the 
expense of greater ordering variability. Observed reliability 
trust also increases under optimistic reporting despite 
deteriorating service performance, indicating that perceived 
supplier reliability may not accurately reflect system-level 
operational risks.

\textbf{Effects of misleading-agent prevalence.}
Figure~\ref{fig:prevalence-thresholds} shows how service 
performance changes as misleading-agent prevalence increases 
from 10\% to 50\%.

Under optimistic reporting, the practical and statistical 
threshold is reached at 10\% prevalence in three topologies 
and at 30\% in the risk-diversified network. Conservative 
reporting reaches the threshold at 10\% across all topologies, 
with limited additional deterioration between 30\% and 50\%. 
Strategic reporting reaches the threshold at 30\% in three 
topologies and at 50\% in the hub-concentrated network. 
Information withholding and reactive reporting remain below 
the practical threshold.

These differences suggest that the sensitivity of supply 
networks to misleading-agent prevalence depends on the 
reporting mechanism and network configuration. Conservative 
reporting appears to exhibit a tipping point, whereas no 
statistically significant evidence of a tipping point is found 
for the other four reporting behaviours. Conservative reporting can lead buyers to overestimate 
delivery risks and place additional orders. Even a small 
proportion of conservative suppliers may therefore create 
substantial upstream pressure, while further increases in 
their proportion have limited additional effects.

\textbf{Temporal evolution and cascading effects.}
Figure~\ref{fig:time-cascade} presents weekly service-level 
differences at 50\% prevalence. The shaded region denotes the 
common demand shock during weeks 41--52. As both control and 
treatment scenarios experience the same shock, the differences 
reflect reporting-induced effects under these conditions.

Optimistic reporting produces the largest and most persistent 
service losses, particularly in the primary single-source 
network. Conservative reporting causes sustained deterioration 
across all topologies, while information withholding and reactive 
reporting produce smaller, largely temporary effects.

Strategic reporting exhibits the clearest temporal variation 
during the demand shock, consistent with its dependence on 
operational and commercial pressure. The cascade-onset criterion 
is met in week 44 in the balanced-distributed and risk-diversified 
networks, and in week 46 in the primary single-source network. 
The largest additional shock-period deterioration is 1.89 
percentage points in the primary single-source network.

Overall, the results demonstrate that local information distortions 
can generate system-level operational consequences without changing 
the calibrated physical delivery behaviour. The magnitude and 
persistence of these effects vary with reporting mechanisms, the 
proportion of misleading agents, and network configurations, 
revealing trade-offs between service performance, ordering stability, 
and perceived supplier reliability.

\section{Conclusions}

This study develops an empirically calibrated multi-agent simulation framework to investigate the emergent effects of misleading supplier behaviour. Using historical delivery records from an engineering company, we construct and validate heterogeneous supplier agents and examine how different reporting mechanisms interact with network topology, behavioural prevalence, and external demand shocks. 

The results show that misleading supplier behaviour can generate substantial system-level effects. Optimistic and conservative reporting produce the largest service losses, while network topology influences backlog propagation and ordering variability. Conservative reporting also appears to exhibit a tipping 
point in service performance as the proportion of 
misleading agents increases.  Moreover, perceived supplier reliability can increase despite deteriorating service performance, highlighting the limitations of relying solely on observed reliability in supply chain management.

The present study focuses on a single industrial dataset, experimentally constructed network structures, and predefined reporting mechanisms and behaviours. Future research could extend the framework to multiple industrial datasets and real-world supply networks, investigate adaptive reporting behaviours in response to changing external circumstances, and explore how interactions between different misleading behaviours influence supply chain resilience.

\section*{DECLARATION OF GENERATIVE AI AND AI-ASSISTED TECHNOLOGIES IN THE WRITING PROCESS}
During the preparation of this work, the authors used ChatGPT (OpenAI) to assist with grammar checking. All scientific content, methodology, analysis, and conclusions were developed and verified by the authors. The authors reviewed and edited the AI-assisted content as necessary and take full responsibility for the content of the publication.

\bibliography{ifacconf}             
                                                   







\appendix

\end{document}